\pdfoutput=1
\documentclass[journal]{IEEEtran}

\usepackage{amsmath,amssymb,amsfonts}
\usepackage{bm}
\usepackage{cite}
\usepackage{graphicx}
\usepackage{algorithm}
\usepackage{algorithmic}

\begin{document}

\title{Gradient-based Parameter Learning for Discrete MALA in Coded MIMO Signal Detection}

\author{Yuto~Kawai, Shunta~Arai, and~Satoshi~Takabe%
\thanks{Y.~Kawai and S.~Arai are with the Department of Mathematical and Computing Science, School of Computing, Institute of Science Tokyo, Meguro-ku, Tokyo 152-8550, Japan (e-mail: kawai.y.be1f@m.isct.ac.jp).}%
\thanks{S.~Takabe is with the Department of Mathematical and Computing Science, School of Computing, Institute of Science Tokyo, Meguro-ku, Tokyo 152-8550, Japan, and also with the Center for Advanced Intelligence Project, RIKEN, Chuo-ku, Tokyo 103-0027, Japan.}}

\maketitle

\begin{abstract}
In large-scale coded MIMO systems, exact maximum-likelihood detection is intractable in the worst case, and exactly calculating soft outputs such as bitwise log-likelihood ratios is computationally more demanding. The discrete Metropolis-adjusted Langevin algorithm (D-MALA) detector is a promising alternative, yet it uses fixed parameters and requires large computational resources for parallelization and convergence of Markov chains. We propose learned D-MALA (LD-MALA), which minimizes the binary cross-entropy loss via a score-based gradient estimator applied to Markov chain trajectories. For $24\times 24$ LDPC-coded MIMO, LD-MALA achieves a $0.52\,\mathrm{dB}$ gain at $\mathrm{BER}=10^{-3}$ while requiring $96.6\%$ fewer FLOPs than the original D-MALA, approaching near-optimal max-log soft-output sphere decoding within $0.19\,\mathrm{dB}$.
\end{abstract}


\section{Introduction}
\label{sec:intro}

Multiple-input multiple-output (MIMO) technology is widely used in wireless communication systems to achieve high spectral efficiency through spatial multiplexing \cite{yang2015,albreem2019}. In coded MIMO receivers using belief propagation (BP) decoding \cite{kschischang2001} for low-density parity-check (LDPC) codes \cite{gallager1962}, the quality of soft outputs, i.e., log-likelihood ratios (LLRs), from a MIMO detector strongly affects error-correcting performance. However, exact maximum-likelihood (ML) detection and calculation of LLRs are computationally intractable for large-scale MIMO. For example, sphere decoding (SD) \cite{schnorr1994,agrell2002} and its soft-output extensions \cite{hochwald2003,zhu2005,guo2006} achieve near-optimal performance by pruning the search tree, but their complexity severely depends on the signal-to-noise ratio (SNR) and channel realizations, especially in the low-to-medium SNR region \cite{hassibi2005}. On the other hand, linear detectors have low complexity, but their performance degrades severely in fully loaded or overloaded MIMO systems \cite{yang2015,albreem2019}.

To improve the trade-off between complexity and reliability, Markov chain Monte Carlo (MCMC)-based MIMO detectors have been studied extensively \cite{farhang2006,hassibi2014,hedstrom2017,gowda2021,zilberstein2023,zhou2024,dmala_tsp2025}. A key advantage of MCMC detectors is that LLRs as soft outputs can be naturally estimated from the generated samples \cite{senst2011}. In particular, the recently proposed discrete Metropolis-adjusted Langevin algorithm (D-MALA) detector \cite{dmala_tsp2025,zhang_dmala2022} uses preconditioned gradient information to sample all coordinates over the discrete signal constellation and achieves reasonable performance. Drawbacks of D-MALA are twofold. First, its internal parameters, such as the step size and temperature, are fixed to manually tuned values, although the optimal values should depend on the system size and computational budget. Second, it requires a large number of updates and parallel Markov chains, leading to large computational complexity.

Meanwhile, data-driven parameter optimization for iterative MIMO detectors using deep unfolding \cite{gregor2010,ito2019,takabe2022} has attracted considerable attention \cite{samuel2019,takabe2019,he2020,takabe2024}. In deep unfolding, parameters are optimized using their gradients computed by backpropagation. Recently, some attempts to optimize internal parameters of MCMC-based algorithms have been proposed \cite{hagiwara2024,miyata2026}. These employ sampling-based or score-based gradient estimators because the Metropolis--Hastings (MH) steps are not differentiable and standard backpropagation is inapplicable.

In this letter, we propose a gradient-based parameter learning method for D-MALA, called learned D-MALA (LD-MALA), to reduce computational complexity while improving soft-output detection performance. Specifically, we optimize dimensionless proposal parameters, named drift scale and proposal variance, together with the temperature parameter offline by minimizing the binary cross-entropy (BCE) loss. To handle discrete transitions and MH accept--reject decisions, we use a score-based gradient estimator \cite{glynn1990,arya2023}. Numerical experiments on a $24\times 24$ LDPC-coded MIMO system show that LD-MALA achieves a $0.52\,\mathrm{dB}$ SNR gain at post-decoding $\mathrm{BER}=10^{-3}$ while requiring $96.6\%$ fewer FLOPs compared with the original D-MALA, approaching near-optimal max-log soft-output SD within $0.19\,\mathrm{dB}$. We also analyze the output LLR distributions to discuss the performance improvement of LD-MALA.

\section{System Model and D-MALA Detector}
\label{sec:model}

In this section, we introduce the coded MIMO system model and review the D-MALA soft-output detector.

\subsection{System Model}
\label{subsec:sys_model}

We consider a single-user MIMO system with $N_t$ transmit antennas and $N_r$ receive antennas. Information bits are encoded by an LDPC code and mapped to transmitted symbols. At the receiver, the MIMO detector computes the LLR of each coded bit and passes the LLRs to a sum-product BP decoder to recover the transmitted bits.

The real-valued equivalent channel model is given by
\begin{equation}
  \mathbf{y} = \mathbf{H}\mathbf{x} + \mathbf{n},
  \label{eq:channel}
\end{equation}
where $N = 2N_t$ and $M = 2N_r$ are the real-valued transmit and receive dimensions, $\mathbf{x} \in \mathcal{A}^N$ is the transmitted symbol vector with the constellation $\mathcal{A} = \{-1/\sqrt{2}, +1/\sqrt{2}\}$ corresponding to the QPSK modulation, $\mathbf{H} \in \mathbb{R}^{M \times N}$ is the real-valued channel matrix, $\mathbf{y} \in \mathbb{R}^{M}$ is the received signal vector, and $\mathbf{n} \in \mathbb{R}^{M}$ is additive white Gaussian noise whose elements have zero mean and variance $\sigma^2/2$. The average received SNR is defined as $\mathrm{SNR} = \mathbb{E}[\|\mathbf{H}\mathbf{x}\|^2] / \mathbb{E}[\|\mathbf{n}\|^2]$, which equals $N_t / \sigma^2$ under i.i.d.\ unit-variance complex Rayleigh fading channels.

Under a uniform prior over $\mathcal{A}^N$, the posterior distribution $\pi(\mathbf{x})$ on the discrete state space $\mathcal{A}^N$ is written as
\begin{equation}
  \pi(\mathbf{x}) = \frac{1}{Z} \exp\bigl(f(\mathbf{x})\bigr), \quad
  f(\mathbf{x}) = - \frac{\|\mathbf{y} - \mathbf{H}\mathbf{x}\|^2}{\sigma^2},
  \label{eq:posterior}
\end{equation}
where $Z = \sum_{\mathbf{x}'\in\mathcal{A}^N} \exp\bigl(f(\mathbf{x}')\bigr)$ is the normalization constant.

The exact LLR for bit $k \in \{1, \dots, N\}$ is defined as
\begin{equation}
  L_k = \ln \frac{\sum_{\mathbf{x}\in\mathcal{A}_{k+}}\exp\bigl(f(\mathbf{x})\bigr)}{\sum_{\mathbf{x}\in\mathcal{A}_{k-}}\exp\bigl(f(\mathbf{x})\bigr)},
  \label{eq:exact_llr}
\end{equation}
where $\mathcal{A}_{k\pm} = \{\mathbf{x} \in \mathcal{A}^N \mid x_k = \pm 1/\sqrt{2}\}$. Because exact evaluation requires summing over $|\mathcal{A}|^N = 2^N$ states, its complexity grows exponentially with $N$. Alternatively, MCMC sampling is used to estimate $L_k$.

\subsection{Discrete MALA (D-MALA)}
\label{subsec:dmala}

MALA is an MCMC method that uses the gradient of the log-posterior in continuous space to propose candidates towards high-probability regions. Discrete MALA (D-MALA) \cite{dmala_tsp2025,zhang_dmala2022} restricts and normalizes this proposal distribution on the discrete lattice $\mathcal{A}^N$. To promote mixing of the Markov chain, an auxiliary target distribution with temperature $\tau > 1$ is introduced on $\mathcal{A}^N$:
\begin{equation}
  \pi_{\mathrm{a}}(\mathbf{x}) \propto \exp\bigl(f(\mathbf{x}) / \tau\bigr).
  \label{eq:aux_dist}
\end{equation}
The preconditioned gradient for proposing a candidate is given by $\mathbf{M}\nabla_{\mathbf{z}}\tilde{f}(\mathbf{x}^{(t)})$, where $\mathbf{M} = (\mathbf{H}^\top\mathbf{H} + \gamma\mathbf{I}_N)^{-1}$ is a preconditioning matrix with damping parameter $\gamma > 0$, and $\tilde{f}(\mathbf{z}) = -\|\mathbf{y} - \mathbf{H}\mathbf{z}\|^2 / \sigma^2$ is a continuous extension of $f$ to $\mathbf{z} \in \mathbb{R}^N$ with $\nabla_{\mathbf{z}}\tilde{f}(\mathbf{x}^{(t)}) = (2/\sigma^2)\mathbf{H}^\top(\mathbf{y} - \mathbf{H}\mathbf{x}^{(t)})$.

Given the state $\mathbf{x}^{(t)} \in \mathcal{A}^N$ at step $t$, the proposal distribution for a candidate $\mathbf{x}' \in \mathcal{A}^N$ factorizes into a coordinate-wise categorical distribution $q(\mathbf{x}' | \mathbf{x}^{(t)}) = \prod_{n=1}^{N} q_n(x'_n | x_n^{(t)})$, where
\begin{equation}
  q_n(x'_n | x_n^{(t)}) = \frac{\exp\bigl(\nu(x'_n)\bigr)}{\sum_{a \in \mathcal{A}} \exp\bigl(\nu(a)\bigr)},
  \label{eq:proposal}
\end{equation}
where
\begin{equation}
  \nu(x'_n) = \frac{1}{2\beta\tau}\bigl[\mathbf{M}\nabla_{\mathbf{z}}\tilde{f}(\mathbf{x}^{(t)})\bigr]_n (x'_n - x_n^{(t)}) - \frac{(x'_n - x_n^{(t)})^2}{2\alpha\beta},
  \label{eq:nu}
\end{equation}
where $\alpha > 0$ is the step size, $\beta > 0$ is the perturbation scaling parameter, and $\nu(x'_n)$ is the log-unnormalized proposal weight combining the preconditioned gradient drift and a quadratic distance penalty from $x_n^{(t)}$. Because of the factorized form, all $N$ coordinates can be sampled in parallel once the gradient is computed.

Based on the MH update rule, the proposed candidate $\mathbf{x}'$ is accepted ($\mathbf{x}^{(t+1)} = \mathbf{x}'$) with probability
\begin{equation}
  A(\mathbf{x}' | \mathbf{x}^{(t)}) = \min\left\{1,\; \exp\left(\frac{f(\mathbf{x}') - f(\mathbf{x}^{(t)})}{\tau}\right)\frac{q(\mathbf{x}^{(t)} | \mathbf{x}')}{q(\mathbf{x}' | \mathbf{x}^{(t)})}\right\},
  \label{eq:accept}
\end{equation}
and rejected ($\mathbf{x}^{(t+1)} = \mathbf{x}^{(t)}$) otherwise.

We run $N_{\mathrm{p}}$ independent Markov chains in parallel for $T$ transitions each. Then, the total number of transitions is $N_{\mathrm{p}}T$. From the final states $\{\mathbf{x}^{[s]}\}_{s=1}^{N_{\mathrm{p}}}$, the estimated LLR $\hat{L}_k$ is computed using importance sampling (IS) \cite{dmala_tsp2025,senst2011}:
\begin{equation}
  \hat{L}_k = \ln \frac{\sum_{s=1}^{N_{\mathrm{p}}} \frac{1}{1 + \exp(-\delta_k^{[s]})}\exp\left(\frac{\tau - 1}{\tau}f(\mathbf{x}_{+1}^{[s]})\right)}{\sum_{s=1}^{N_{\mathrm{p}}} \frac{1}{1 + \exp(+\delta_k^{[s]})}\exp\left(\frac{\tau - 1}{\tau}f(\mathbf{x}_{-1}^{[s]})\right)},
  \label{eq:is_llr}
\end{equation}
where $\delta_k^{[s]} = \bigl(f(\mathbf{x}_{+1}^{[s]}) - f(\mathbf{x}_{-1}^{[s]})\bigr)/\tau$, and $\mathbf{x}_{\pm 1}^{[s]}$ respectively denotes the vector obtained by replacing only the $k$-th element of $\mathbf{x}^{[s]}$ with $\pm 1/\sqrt{2}$. Algorithm~\ref{alg:dmala} summarizes this D-MALA-based soft MIMO detection procedure \cite{dmala_tsp2025}. Hereinafter, we denote D-MALA with $N_{\mathrm{p}}$ parallel chains and $T$ iterations by $\text{D-MALA}(N_{\mathrm{p}}, T)$.

\begin{algorithm}[t]
\caption{D-MALA-based soft MIMO detection \cite{dmala_tsp2025}}
\label{alg:dmala}
\small
\begin{algorithmic}[1]
\REQUIRE $\mathbf{y}, \mathbf{H}, \sigma^2, \alpha, \beta, \gamma, \tau, N_{\mathrm{p}}, T$
\ENSURE Estimated LLRs $\{\hat{L}_k\}_{k=1}^{N}$
\STATE Compute $\mathbf{M} = (\mathbf{H}^\top\mathbf{H} + \gamma\mathbf{I}_N)^{-1}$
\FOR{$s = 1$ to $N_{\mathrm{p}}$ \textbf{in parallel}}
  \STATE Initialize $\mathbf{x}^{(0)} \in \mathcal{A}^N$, compute $f(\mathbf{x}^{(0)})$ and $q_n(\cdot | x_n^{(0)})$ via Eqs.~(\ref{eq:proposal})--(\ref{eq:nu})
  \FOR{$t = 0$ to $T - 1$}
    \STATE Sample $x'_n \sim q_n(\cdot | x_n^{(t)})$ for $n = 1, \dots, N$ in parallel
    \STATE Compute $f(\mathbf{x}')$, $q_n(\cdot | x'_n)$, and $A(\mathbf{x}' | \mathbf{x}^{(t)})$ via Eq.~(\ref{eq:accept})
    \STATE Draw $u \sim \mathcal{U}(0, 1)$
    \IF{$u < A(\mathbf{x}' | \mathbf{x}^{(t)})$}
      \STATE $\mathbf{x}^{(t+1)} = \mathbf{x}'$,\; $f(\mathbf{x}^{(t+1)}) = f(\mathbf{x}')$,\; $q_n(\cdot | x_n^{(t+1)}) = q_n(\cdot | x'_n)$
    \ELSE
      \STATE $\mathbf{x}^{(t+1)} = \mathbf{x}^{(t)}$,\; $f(\mathbf{x}^{(t+1)}) = f(\mathbf{x}^{(t)})$,\; $q_n(\cdot | x_n^{(t+1)}) = q_n(\cdot | x_n^{(t)})$
    \ENDIF
  \ENDFOR
  \STATE Set $\mathbf{x}^{[s]} = \mathbf{x}^{(T)}$
\ENDFOR
\FOR{$k = 1$ to $N$}
  \STATE Compute $\hat{L}_k$ from $\{\mathbf{x}^{[s]}\}_{s=1}^{N_{\mathrm{p}}}$ via Eq.~(\ref{eq:is_llr})
\ENDFOR
\end{algorithmic}
\end{algorithm}

\section{Gradient-Based Parameter Learning for D-MALA}
\label{sec:proposed}

In this section, we formulate the gradient-based parameter learning framework for D-MALA, including a score-based gradient estimator.

\subsection{Parameterization and Objective Function}
\label{subsec:param_obj}

In \cite{dmala_tsp2025}, the hyperparameters for QPSK are empirically fixed to $\alpha = \sigma^2$, $\beta = 1/(2\sigma^2)$, $\gamma = \sigma^2$, and $\tau = 2$. However, the optimal parameter values generally depend on the system size and the transition budget $(N_{\mathrm{p}}, T)$. In this study, we fix $\gamma = \sigma^2$ and rewrite Eqs.~(\ref{eq:proposal})--(\ref{eq:nu}) by completing the square:
\begin{equation}
  q_n(x'_n | x_n^{(t)}) \propto \exp\left(-\frac{\bigl(x'_n - x_n^{(t)} - c\, u_n^{(t)}\bigr)^2}{2w^2}\right),
  \label{eq:prop_cw}
\end{equation}
where $\mathbf{u}^{(t)} = \mathbf{M}\mathbf{H}^\top(\mathbf{y} - \mathbf{H}\mathbf{x}^{(t)})$. The dimensionless parameters $(c, w^2)$ directly represent the drift scale and variance of the proposal independently of $\sigma^2$, and satisfy $\alpha = \tau c \sigma^2$ and $\beta = w^2 / (\tau c \sigma^2)$. The original values in \cite{dmala_tsp2025} correspond to $(c, w^2, \tau) = (0.5, 0.5, 2)$. Together with $\tau$, we optimize the log-space parameter vector $\bm{\phi} = (\ln c,\; \ln w^2,\; \ln \tau)^\top$.

Let $s_k \in \{-1, +1\}$ be the sign corresponding to the $k$-th true transmitted bit and $\hat{L}_k$ be its estimated LLR. Our aim is to minimize the expected BCE loss per block, $\mathcal{J}(\bm{\phi}) = \mathbb{E}[\ell(\hat{\mathbf{L}}, \mathbf{s})]$, where $\ell(\hat{\mathbf{L}}, \mathbf{s}) = (1/N)\sum_{k=1}^{N}\ln\bigl(1 + \exp(-s_k\hat{L}_k)\bigr)$.

\subsection{Score-Function Gradient Estimation}
\label{subsec:score_grad}

Because D-MALA updates include discrete sampling and MH accept--reject steps, the generated samples cannot be differentiated analytically with respect to $\bm{\phi}$. We therefore employ score-based gradient estimation along with a Markov chain trajectory \cite{glynn1990,arya2023}.

For the $j$-th chain ($j \in \{1, \dots, N_{\mathrm{p}}\}$), let $\mathbf{x}_j^{(t)}$ and $\mathbf{x}'^{(t)}_j$ be the state and proposed candidate at step $t$, respectively, and define the trajectory as $\bm{\xi}_j = (\mathbf{x}_j^{(0)}, \mathbf{x}'^{(0)}_j, \mathbf{x}_j^{(1)}, \dots, \mathbf{x}'^{(T-1)}_j, \mathbf{x}_j^{(T)})$. Let $I_j^{(t)} = \mathbb{I}(\mathbf{x}_j^{(t+1)} = \mathbf{x}'^{(t)}_j) \in \{0, 1\}$ be the acceptance indicator, where $\mathbb{I}(\mathcal{P})$ takes $1$ if $\mathcal{P}$ is true and $0$ otherwise. Then the log-probability of the trajectory $\ln P(\bm{\xi}_j ; \bm{\phi})$ is given by
\begin{align}
  \ln P(\bm{\xi}_j; \bm{\phi}) &= \sum_{t=0}^{T-1} \Bigl[\ln q(\mathbf{x}'^{(t)}_j | \mathbf{x}_j^{(t)}) + \mathbb{I}(\mathbf{x}'^{(t)}_j \neq \mathbf{x}_j^{(t)}) \nonumber\\
  &\quad \times \bigl\{I_j^{(t)}\ln A_j^{(t)} + (1 - I_j^{(t)})\ln(1 - A_j^{(t)})\bigr\}\Bigr],
  \label{eq:log_path}
\end{align}
where $A_j^{(t)} = A(\mathbf{x}'^{(t)}_j | \mathbf{x}_j^{(t)})$.

To reduce the variance of the estimator, we subtract the leave-one-out (LOO) loss $\ell_{(-j)}$ computed from the remaining $N_{\mathrm{p}} - 1$ chains as a baseline, inspired by \cite{mnih2016}. Adding the direct derivative $\partial \ell / \partial \bm{\phi}$ arising from the explicit dependence of the IS weights in Eq.~(\ref{eq:is_llr}) on $\tau$, we obtain the unbiased gradient estimator for D-MALA and IS, which is given by
\begin{equation}
  \hat{\mathbf{g}} = \sum_{j=1}^{N_{\mathrm{p}}} \bigl(\ell - \ell_{(-j)}\bigr)\nabla_{\bm{\phi}}\ln P(\bm{\xi}_j ; \bm{\phi}) + \frac{\partial \ell}{\partial \bm{\phi}}.
  \label{eq:score_grad}
\end{equation}

For training in the $24\times 24$ MIMO system, we initialized the parameters at $(c, w^2, \tau) = (0.5, 0.5, 2.0)$, set $(N_{\mathrm{p}}, T) = (32, 25)$, and drew the training SNR uniformly from $[7, 9]\,\mathrm{dB}$. We used Adam \cite{kingma2015} with an initial learning rate of $3\times 10^{-3}$, a mini-batch size of $256$, and $2{,}048$ updates. Hereinafter, we refer to the detector with learned parameters as $\text{LD-MALA}(N_{\mathrm{p}}, T)$.

\section{Numerical Results}
\label{sec:results}

In this section, we evaluate the training behavior, complexity, BER performance, and LLR calibration of LD-MALA.

We evaluated the detection performance in a $24 \times 24$ MIMO system ($N = M = 48$) with QPSK modulation over i.i.d.\ fast Rayleigh fading channels. An IEEE 802.11n LDPC code \cite{ieee80211n} of length $1{,}944$ and rate $3/4$ was used, and sum-product BP decoding \cite{kschischang2001} was performed with up to $50$ iterations and early termination when all parity-check equations were satisfied. At each SNR point, all detectors were evaluated on the same $3{,}075$ codewords.

\begin{figure}[t]
\centering
\includegraphics[width=\columnwidth]{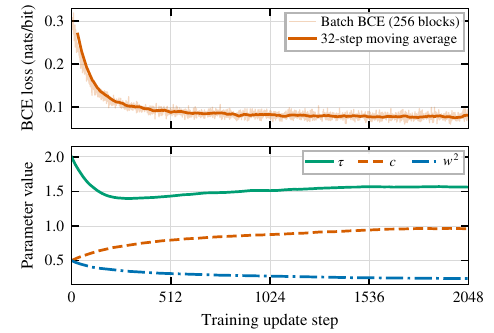}
\caption{Evolution of the batch BCE loss (top) and parameters $(c, w^2, \tau)$ (bottom) during training in a $24\times 24$ MIMO system.}
\label{fig:train_curve}
\end{figure}

Figure~\ref{fig:train_curve} shows the evolution of the batch BCE loss and the parameters $(c, w^2, \tau)$ during training. Starting from $(0.5, 0.5, 2.0)$, the parameters converged smoothly to $(c, w^2, \tau) = (0.960, 0.239, 1.562)$ after $2{,}048$ updates, while the BCE loss decreased rapidly within the first $500$ updates. The larger $c \approx 1$ corresponds to a near-full preconditioned gradient step in Eq.~(\ref{eq:prop_cw}), speeding up convergence within $T = 25$ steps, whereas the smaller $w^2$ suppresses excessive simultaneous flips and maintains MH acceptance near high-probability states. Lowering $\tau$ brings $\pi_{\mathrm{a}}(\mathbf{x})$ closer to $\pi(\mathbf{x})$ and reduces IS weight variance in Eq.~(\ref{eq:is_llr}) under $N_{\mathrm{p}} = 32$. At $\mathrm{SNR} = 7.5\,\mathrm{dB}$, $\text{LD-MALA}(32, 25)$ reduced the mean proposed flips in the last five steps from $7.14$ to $2.41$, raised the non-self MH acceptance rate from $10.4\%$ to $17.8\%$, and increased the mean IS effective sample size from $1.81$ to $9.40$ compared with $\text{D-MALA}(32, 25)$.

In the following experiments, we compared LD-MALA with the original D-MALA and near-optimal max-log soft-output SD. For hard-decision ML detection, we used Schnorr--Euchner SD \cite{schnorr1994}, labeled by ``SD.'' For soft-output detection, we used near-optimal max-log SD without list truncation, labeled by ``Max-log SD'' \cite{zhu2005}, which computes an approximate LLR by $\max_{\mathbf{x}\in\mathcal{A}_{k+}} f(\mathbf{x}) - \max_{\mathbf{x}\in\mathcal{A}_{k-}} f(\mathbf{x})$ for each bit and feeds the LLRs to the BP decoder.

Table~\ref{tab:summary} compares the total number of transitions $N_{\mathrm{p}}T$, the inference complexity per vector in FLOPs, and the required SNR to achieve post-decoding $\mathrm{BER} = 10^{-3}$. The inference complexity was defined as the total number of additions and multiplications from preconditioning to LLR computation. Compared with the original $\text{D-MALA}(128, 100)$ and $\text{D-MALA}(256, 100)$, $\text{LD-MALA}(32, 25)$ required $1/16$ and $1/32$ as many total transitions, respectively, which reduced the FLOPs by $93.2\%$ and $96.6\%$. Because SD dynamically shrinks its search radius \cite{agrell2002}, its complexity severely depended on the SNR and channel realizations \cite{hassibi2005}. Near $\mathrm{BER} = 10^{-3}$ ($\mathrm{SNR} = 7.5\,\mathrm{dB}$), $\text{Max-log SD}$ required about $188$ times more FLOPs on average than $\text{LD-MALA}(32, 25)$. Even hard-decision $\text{SD}$ required an average of $3.40\times 10^7$ to $1.14\times 10^8$ FLOPs/vector at $5.0$--$7.5\,\mathrm{dB}$.

\begin{table}[t]
\centering
\caption{Comparison of Complexity per Vector and Required SNR at Post-Decoding $\mathrm{BER} = 10^{-3}$ ($24\times 24$ MIMO).}
\label{tab:summary}
\tabcolsep 4.5pt
\begin{tabular}{lccc}
\hline
Method & $N_{\mathrm{p}}\times T$ & FLOPs/vector & SNR ($\mathrm{BER}=10^{-3}$) \\
\hline
 & $32\times 25$ & $1.70\times 10^7$ & $13.64\,\mathrm{dB}$ \\
D-MALA \cite{dmala_tsp2025} & $128\times 100$ & $2.50\times 10^8$ & $8.27\,\mathrm{dB}$ \\
 & $256\times 100$ & $5.00\times 10^8$ & $7.87\,\mathrm{dB}$ \\
\hline
LD-MALA & $32\times 25$ & $1.70\times 10^7$ & $7.35\,\mathrm{dB}$ \\
Max-log SD & --- & $3.20\times 10^9\,^*$ & $7.17\,\mathrm{dB}$ \\
\hline
\end{tabular}
\vskip 1mm
{\footnotesize $^*$Mean FLOPs per vector at $\mathrm{SNR} = 7.5\,\mathrm{dB}$ over $50$ codewords.}
\end{table}

\begin{figure}[t]
\centering
\includegraphics[width=\columnwidth]{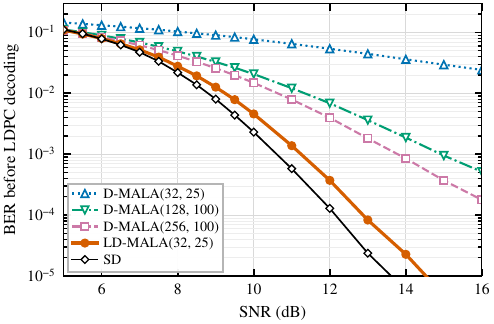}
\caption{BER performance comparison before LDPC decoding in a $24\times 24$ MIMO system with QPSK modulation under fast Rayleigh fading.}
\label{fig:ber_pre}
\end{figure}

\begin{figure}[t]
\centering
\includegraphics[width=\columnwidth]{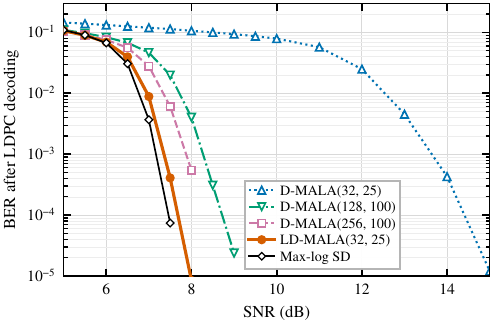}
\caption{BER performance comparison after LDPC decoding in the same system as Fig.~\ref{fig:ber_pre}. Missing points at higher SNRs indicate zero observed errors.}
\label{fig:ber_bp}
\end{figure}

Figure~\ref{fig:ber_pre} shows the hard-decision coded BER before LDPC decoding. $\text{LD-MALA}(32, 25)$ outperformed all settings of the original D-MALA, achieving SNR gains of $0.80\,\mathrm{dB}$ at $\mathrm{BER} = 3\times 10^{-2}$ and $2.54\,\mathrm{dB}$ at $\mathrm{BER} = 10^{-3}$ over $\text{D-MALA}(256, 100)$. At $\mathrm{BER} = 3\times 10^{-2}$, the gap between $\text{LD-MALA}(32, 25)$ and $\text{SD}$ was kept within $0.26\,\mathrm{dB}$.

Figure~\ref{fig:ber_bp} shows the information-bit BER after LDPC decoding. At $\mathrm{BER} = 10^{-3}$, the original D-MALA$(256, 100)$ required $7.87\,\mathrm{dB}$, whereas LD-MALA$(32, 25)$ required $7.35\,\mathrm{dB}$. Thus, LD-MALA$(32, 25)$ achieved an SNR gain of $0.52\,\mathrm{dB}$ while requiring $96.6\%$ fewer FLOPs. Furthermore, the gap to Max-log SD ($7.17\,\mathrm{dB}$) narrowed to $0.19\,\mathrm{dB}$ after decoding.

\begin{figure}[t]
\centering
\includegraphics[width=\columnwidth]{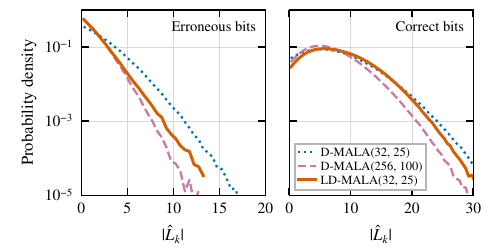}
\caption{Probability density of output LLR magnitudes $|\hat{L}_k|$ for erroneous bits (left) and correct bits (right) at $\mathrm{SNR} = 7.5\,\mathrm{dB}$.}
\label{fig:llr_dist}
\end{figure}

To discuss the performance improvement of LD-MALA, we evaluated the distributions of output LLR magnitudes $|\hat{L}_k|$ for erroneous and correct bits at $\mathrm{SNR} = 7.5\,\mathrm{dB}$, as shown in Fig.~\ref{fig:llr_dist}. Compared with the original $\text{D-MALA}(32, 25)$, $\text{LD-MALA}(32, 25)$ suppressed the overconfident tail on erroneous bits, reducing the mean $|\hat{L}_k|$ on erroneous bits from $2.18$ to $1.44$ while increasing that on correct bits from $7.29$ to $7.64$. Correspondingly, the optimal scaling factor $a^*$ that minimizes the BCE loss for scaled LLRs $a\hat{L}_k$ improved from $0.52$ to $0.96$, indicating better LLR calibration. Even compared with $\text{D-MALA}(256, 100)$, $\text{LD-MALA}(32, 25)$ yielded larger $|\hat{L}_k|$ on correct bits with comparable suppression on erroneous bits. On the other hand, optimally scaling the LLRs of the original $\text{D-MALA}(32, 25)$ and $\text{D-MALA}(256, 100)$ improved their BERs after LDPC decoding to $1.08\times 10^{-1}$ and $5.97\times 10^{-3}$, respectively, which are still inferior to that of $\text{LD-MALA}(32, 25)$ ($4.09\times 10^{-4}$). These suggest that the performance gain comes not only from LLR scale calibration, but also from improved Markov chain sampling quality and IS readout.

\section{Conclusion}
\label{sec:conclusion}

In this letter, we proposed LD-MALA, a gradient-based parameter learning method for D-MALA in LDPC-coded MIMO detection. By parameterizing the proposal with dimensionless variables and temperature and applying a score-based gradient estimator with an LOO baseline to discrete Markov chain trajectories, we directly minimized the expected BCE loss. For $24\times 24$ QPSK MIMO, $\text{LD-MALA}(32, 25)$ achieved a $0.52\,\mathrm{dB}$ SNR gain at post-decoding $\mathrm{BER} = 10^{-3}$ with $96.6\%$ fewer FLOPs than $\text{D-MALA}(256, 100)$, approaching $\text{Max-log SD}$ within $0.19\,\mathrm{dB}$. Future work includes higher-order modulations, spatially correlated channels, imperfect channel estimation, and iteration-dependent parameter schedules.

\section*{Acknowledgement}
This work is partly supported by JSPS Grant Numbers 26K14992 (ST) and 25K21297 (SA), and JST, CRONOS Grant Number JPMJCS25N5.

\end{document}